\documentclass[%
 aip,
 amsmath,amssymb,
 reprint,%
]{revtex4-1}

\usepackage{graphicx}
\usepackage{dcolumn}
\usepackage{bm}

\usepackage[utf8]{inputenc}
\usepackage[T1]{fontenc}
\usepackage{mathptmx}
\usepackage{etoolbox}

\makeatletter
\def\@email#1#2{%
 \endgroup
 \patchcmd{\titleblock@produce}
  {\frontmatter@RRAPformat}
  {\frontmatter@RRAPformat{\produce@RRAP{*#1\href{mailto:#2}{#2}}}\frontmatter@RRAPformat}
  {}{}
}%
\makeatother
\begin{document}

\preprint{AIP/123-QED}

\title[Neutral Gas Loading and Drive Voltage Effects on Magnetoplasmadynamic Acceleration Characteristics]{Neutral Gas Loading and Drive Voltage Effects on Magnetoplasmadynamic Acceleration Characteristics}
\author{J.K. Smythe}
 \affiliation{ 
Aerospace and Energetics Research Program, University of Washington, Seattle, Washington 98195-2400, USA
}%
\author{U. Shumlak}%
\affiliation{ 
Aerospace and Energetics Research Program, University of Washington, Seattle, Washington 98195-2400, USA
}%

\date{\today}

\begin{abstract}
Self-fielded coaxial plasma guns (CPGs) are a simple method towards high energy plasma flows. The resulting directed plasma can be implemented for fueling in a sheared-flow-stabilized (SFS) Z pinch. Obtaining a better understanding of how the initial conditions, namely neutral gas loading and applied voltage, affect the run-down physics of the accelerator is needed to best fuel the Z pinch. Developing a robust method to control detonation or deflagration rundown will help inform operating parameters depending on the fueling needs. A detonation wave will be coupled to the particles' velocity and will compress the plasma axially as it sweeps up more neutrals, turning into a shock. A deflagration wave's velocity is independent of the particle velocity and can be maintained in a steady-state manner. A sweep of gas injection timings, pressures and voltages on the University of Washington's ZaP-HD Sheared-Flow-Stabilized Z-Pinch device was completed to shed light on this question. An array of magnetic field probes was utilized to produce magnetograms to illustrate the spatio-temporal behavior of the magnetic flux. Electrical characteristics of the device, along with the Maecker thrust formula were then used to infer mass flow. The mass flow continuously scaled with applied voltage. However, the front velocity capped out at 5.5 cm/$\mu$s before max voltage was reached, implying the critical ionization velocity (CIV) is setting the limit. The outer valve timing dominated the control of acceleration behavior. The chosen timing acted as a control knob to select between detonation or deflagration depending on neutral gas load relative to breakdown location. In both operating regimes, the wave fronts were found to exhibit composite behavior rather than idealized, single mode behavior.   
\end{abstract}

\maketitle

\section{Introduction}
Coaxial plasma guns have been studied since the 1950s \cite{Marshall} for their applications to broader fields within plasma physics. One such application is to create a compression target for a shear-flow-stabilized (SFS) Z pinch. \cite{Shumlak,og_zaphd} The ZaP device studied ways of maintaining deflagration plasmas to continuously feed the pinch for extended periods of time \cite{zap_accel}. While the plasma is being accelerated within the annulus, it is well studied that Alfv\'{e}n's critical ionization velocity (CIV) limits the front speed for plasmas with less than full ionization. \cite{aflven,choureiri_CIV} For the purposes of this research, the front speed is defined as the speed at which the magnetic flux propagates down the accelerator. Once the plasma exits the coaxial volume, these accelerators have been shown to create sheared profiles within the exhaust plasma.\cite{Shumlak,Underwood} While designs can vary in complexity and size, the basic operation utilizes coaxial electrodes fed by a gas puff valve and driven via a capacitor bank. 
\begin{figure}
    \centering
    \includegraphics[width=\linewidth]{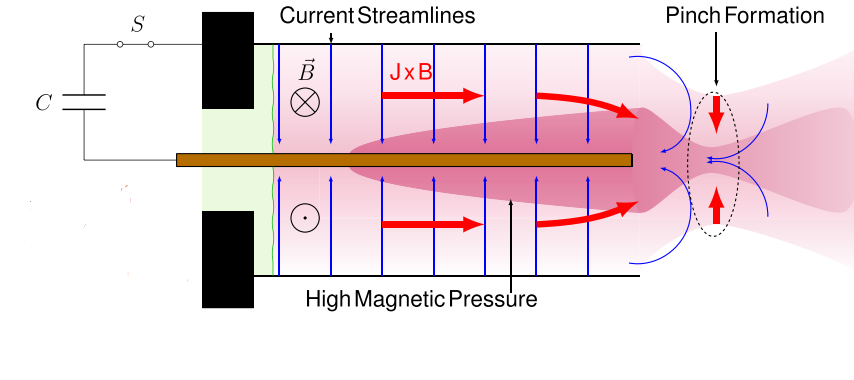}
    \caption{Basic operation of a coaxial plasma gun.\cite{Underwood}. Neutral gas (light green) is injected into the coaxial annulus. A potential difference between the electrodes supplied by the capacitor breaks down the gas into a plasma. The radially flowing current and azimuthal magnetic field generated by the return current through the cathode accelerates the plasma downstream via the Lorentz force.}
    \label{fig:cpg_operation}
\end{figure}
Neutral gas is injected into the annulus by a fast acting gas puff valve before a switch is closed connecting the capacitor to the electrodes. This produces a sufficient electric field such that the gas breaks down into a plasma, closing the circuit. The breakdown can also be achieved by first applying voltage to the electrodes and using Paschen's law to standoff the voltage until gas is present. The radially flowing current interacts with the azimuthal magnetic field to produce a force down the axis via the $\vec{j} \times \vec{B}$ force known as the Lorentz force. Once the plasma reaches the exit of the accelerator, the current streamlines now become curved as a magnetic flux bubble is blown, Fig.~\ref{fig:cpg_operation}. This curvature turns the Lorentz force such that it now has a radial component, pinching the plasma down on axis. 
\par The resulting plasma jets from these accelerators have been shown to exhibit sufficient sheared flow to stabilize the kink mode that is present in pinch like structures \cite{Underwood}$^,$\cite{stanford_plume_character}. Given the correct initial conditions, a thick, quasi-stationary deflagration wave can be maintained to produce high energy flows for Z-pinch fueling \cite{Cheng}. Understanding how neutral gas loading and drive voltage affect the operational behavior of the accelerator will help inform future design of coaxial accelerator fueling devices. The theoretical and experimental performance\cite{Computation_investigation}$^,$\cite{exp_and_theo_of_coaxail} and dimensional scaling \cite{thruster_scaling}$^,$\cite{Scale_effects} of these coaxial accelerators have been studied for relatively small, end-fed devices. ZaP-HD has the unique ability to alter the gas distribution through its gas injection halfway down the accelerator. This novel gas loading allows research into the possibility of choosing between a detonation or deflagration as the primary acceleration mode. Additionally, the velocity limitation of the CIV is explored within ZaP-HD.  

\section{Theory of Magnetohydrodynamic (MHD) Acceleration}
Coaxial plasma accelerators are the simplest way to form and accelerate plasma with high energies since the plasma is in direct contact with the driving electrodes. The so called self-field CPG refers to a configuration where the magnetic field geometry is purely generated by the current that flows through the plasma as opposed to applied field CPGs \cite{applied_field} with external coils. 
\par
\begin{figure}
    \centering
    \includegraphics[width=\linewidth]{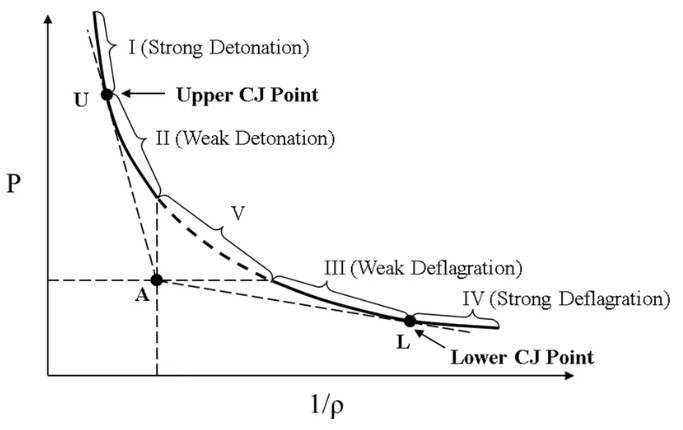}
    \caption{The Rankine-Hugoniot conditions represent the possible thermodynamic states after a shock passes a region of $p_0$ and $\rho_0$. This curve of possibilities is broken up into five regions, with four of those providing physical meaning. These are the strong detonation, weak detonation, weak deflagration and strong deflagration zones. The Chapman-Jouguet points denote where the flow becomes sonic for each wave type, separating weak and strong wave zones.\cite{RH_diagram}}
    \label{fig:RH}
\end{figure}

 Once breakdown occurs, the high level characteristics of the accelerating wave can have analogies drawn to combustion processes \cite{Cheng}. Two primary waves can be formed, either a deflagration wave or a detonation wave, depending on the pressure and specific volume of the thermodynamic state after the front has passed, Fig. \ref{fig:RH}.
The key characteristic difference between these two opposing wave operations is the direction they move in reference to utilized mass. In a detonation wave, the wave and swept up particles will move in the same direction and the particle speed will be limited by the wave speed. In a deflagration, the particles are not bound to the wave itself. Rather, the deflagration wave may be stationary or transit depending on the pressure balance across the wave. In the reference frame of the wave itself, the accelerated particles will always move away from the front.  
    \subsection{Deflagration}
    Because a deflagration wave does not inherently move with the plasma as with a detonation wave, the plasma is accelerated to a much higher velocity than the wave itself will ever achieve. With properly balanced fluxes, the deflagration wave will become stationary in the lab frame. Consequently, the plasma is only accelerated over the thickness of the wave, creating a linear spatio-temporal evolution of magnetic flux in the CPG. While the combustion analogy is beneficial for gaining intuition about high level wave behavior in a plasma, an idealized MHD conservation method should be applied to a 1D channel flow treatment instead of assuming a heat addition term through ionization \cite{Cheng}. 
    \begin{figure}
        \centering
        \includegraphics[width=\linewidth]{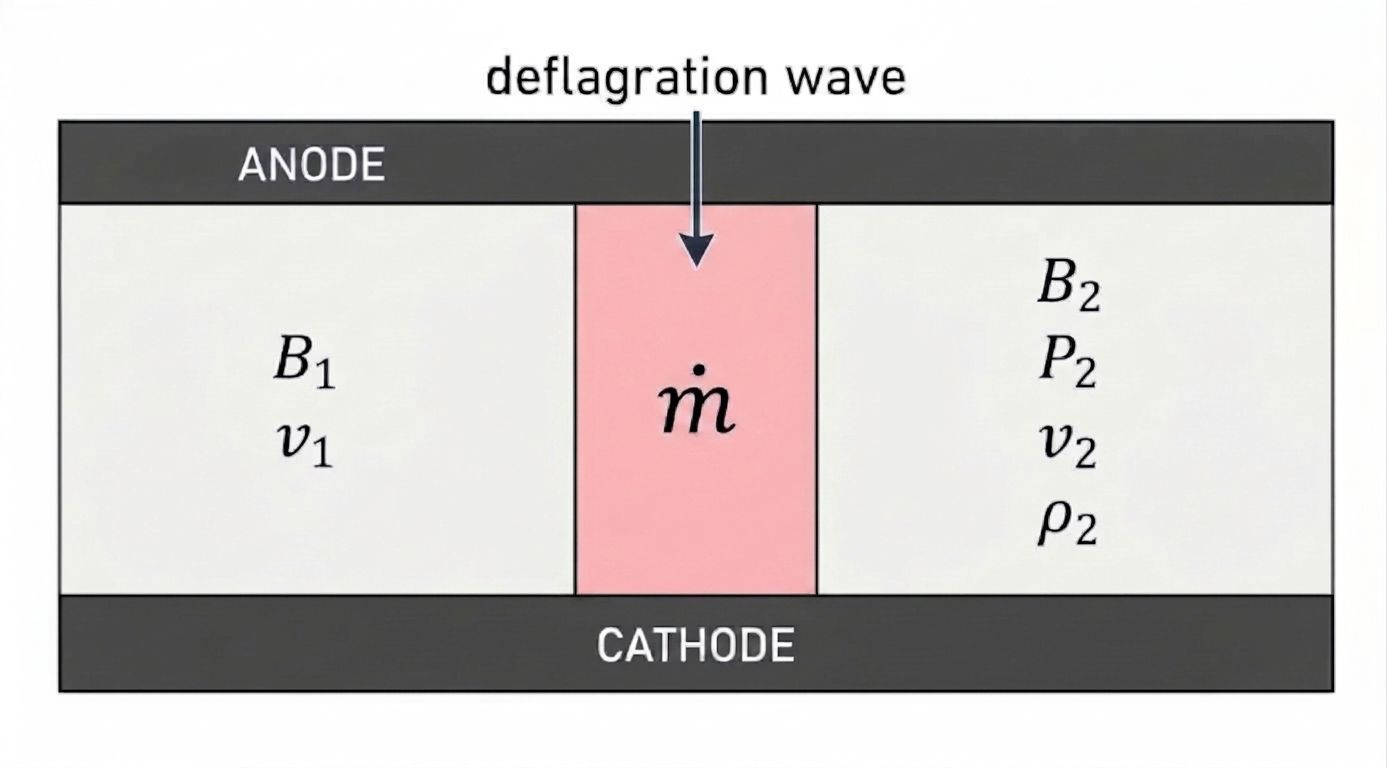}
        \caption{1D channel treatment of a steady state deflagration wave. Upstream in region 1, there exists neutral gas, a magnetic field and a characteristic flux velocity. Neutral gas pressure and velocity are assumed much less than their ionized counterparts so they are ignored. Once region 1 passes through the deflagration wave, ionization and acceleration occurs. Region 2 then has magnetic field, plasma pressure, density and velocity. The frozen in flux assumption is taken so the field flux and plasma velocities are equal.}
        \label{fig:1D_deflagration}
    \end{figure}
    \begin{equation}
        \rho_2 v_2 = \dot{m}
        \label{eq:mass_cons}
    \end{equation}
    \begin{equation}
        \rho_2 v_2^2 + p_2 + \frac{B_2^2}{2\mu_0} = \frac{B_1^2}{2\mu_0}
        \label{eq:momentum}
    \end{equation}
    \begin{equation}
        \left(\frac{1}{2}\rho_2v_2^2+\frac{\gamma}{\gamma-1}p_2+\frac{B_2^2}{\mu_0}\right)v_2=\frac{B_1^2}{\mu_0}v_1
        \label{eq:energy}
    \end{equation}
    The mass Eq.~\ref{eq:mass_cons}, momentum Eq.~\ref{eq:momentum}, and energy Eq.~\ref{eq:energy} need to be closed via Ohm's law, Eq.~\ref{eq:ohms}. By assuming that the resistivity is negligible, Ohm's law can be written as,
    \begin{equation}
        E=vB.
        \label{eq:ohms}
    \end{equation}
    Since the voltage applied between the anode and cathode is uniform across its extent, the electric field in region 1 and region 2 of Fig. \ref{fig:1D_deflagration} should be the same,
    \begin{equation}
        v_1B_1=v_2B_2.
        \label{eq:Ohms_closing}
    \end{equation}
    Combining Eq. \ref{eq:energy} and \ref{eq:Ohms_closing},
    \begin{equation}
        \frac{1}{2}\rho_2v_2^2+\frac{\gamma}{\gamma-1}p_2=\frac{B_2(B_1-B_2)}{\mu_0}.
        \label{eq:mom_ohm}
    \end{equation}
    Furthermore, Eq. \ref{eq:mass_cons} and \ref{eq:momentum} can be substituted in for the mass and pressure terms respectively in Eq. \ref{eq:mom_ohm}. Then a magnetic ratio across the wave defined as $r=B_2/B_1$ can be utilized to write an equation that provides a thrust parameter in terms of the upstream magnetic field and the magnetic ratio
    \begin{equation}
    \dot{m}v=\frac{B_1^2}{\mu_0(\gamma+1)}(1-r)[(2-\gamma)r+\gamma].
    \label{eq:thrust_param}
    \end{equation}
    Upstream is defined as locations toward the breech side of the accelerator. Lastly, for a monatomic plasma where $\gamma=5/3$, Eq. \ref{eq:thrust_param} becomes
    \begin{equation}
        \dot{m}v=\frac{B_1^2}{8\mu_0}(1-r)(r+5).
        \label{eq:thrust_gamma}
    \end{equation}
    The thrust parameter now depends only on the upstream and downstream magnetic fields. These equations can also be utilized to calculate the downstream conditions and magnetosonic mach number after the wave has passed to compare to the Rankine-Hugoniot curve. 
    
    \subsection{Detonation}
    Unlike a deflagration wave, a detonation wave accelerates with the plasma as it sweeps up neutral gas, ionizing and compressing the plasma. The aptly named snowplow accretes mass during its rundown, forming a localized current sheet as the plasma is continuously accelerated. The continued acceleration will create a curved trend when viewing a front position vs time plot. This is the key differentiating factor between detonations and deflagrations when viewing the spatio-temporal evolution of the magnetic flux within a CPG.
    \par As with combustion gas dynamics \cite{Courant_Friedrichs}, a plasma detonation creates a strong shock wave \cite{doi:10.2514/6.1965-123} that chokes the flow. The upper Chapman-Jouguet point on the Rankine-Hugoniot curve represents where the detonation is self-sustaining and entropy generation is at a minimum \cite{Cheng}. A snowplow ratio between neutral ram pressure and magnetic pressure can be defined as
    \begin{equation}
        S = \frac{2\mu_0 \rho_1 u_1^2}{B^2}
        \label{eq:S}
    \end{equation}
    where $\rho_1$ is the neutral gas density ahead of the front and $u_1$ is the front speed, which is not necessarily equal to the plasma speed. For a ratio near unity, momentum transfer from the magnetic field into newly ionized/swept gas governs the front velocity directly. Changes in axial neutral density or bank current translate cleanly into local acceleration of the front. An exact momentum balance of $S=1$ results in strong piston-front coupling and is defined as the overdriven limit for a snowplow. $S>1$ allows for a post front state closer to the ideal Chapman-Jouguet criterion for a self-sustained wave. $S<1$ reflects an unsteady acceleration of the accreted mass and the excess magnetic pressure can drive canting and blow-by in 2D \cite{blowby}. For an accelerating snowplow, $S=1-ma/F$, for snowplow mass ($m$), acceleration ($a$) and Lorentz force ($F$), which is less than one for a 1D treatment. 
    
    \subsection{Thrust Created by the CPG}
    The thrust can be estimated via the Maecker equation,
    \begin{equation}
        T_M=\frac{\mu_0 I^2}{4\pi}\left(\text{ln}\frac{r_a}{r_c}+\frac{3}{4}\right),
        \label{eq:maecker}
    \end{equation}
    where the only variables are the total current being driven and the radius of the anode and cathode. This estimation is only valid for currents greater than 25 kA where the measured thrust agrees well with the Maecker equation \cite{Choueiri}. By assuming the momentum thrust is much greater than the pressure thrust, the Maecker equation can be related to the mass flow leaving the accelerator
    \begin{equation}
        T_M=\dot{m}v.
        \label{eq:thrust}
    \end{equation}
    This allows calculation of an inferred exit mass flow that is proportional to $I^2/v$, requiring measurements of only two quantities.
\section{Experimental Approach}

    \subsection{The University of Washington's ZaP-HD Experiment}
\begin{figure*}
        \centering
        \includegraphics[width=\linewidth]{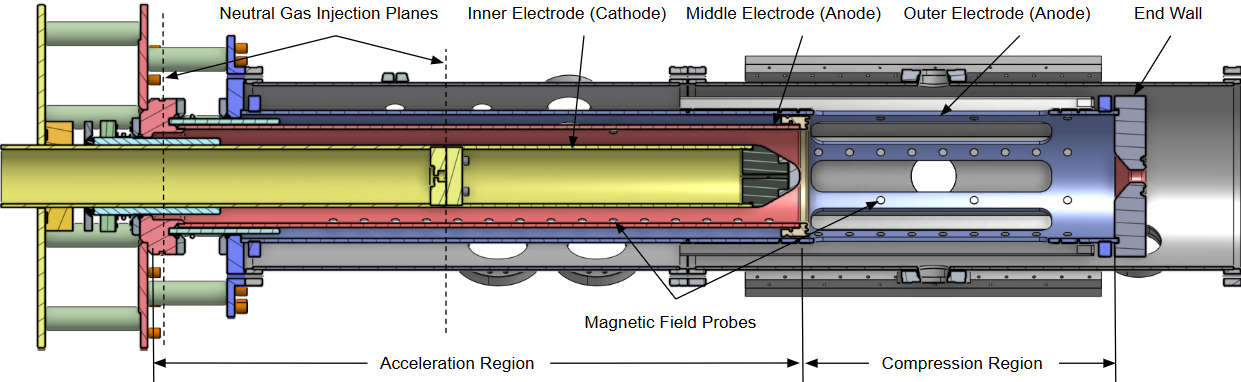}
        \caption{Cross section of the ZaP-HD SFS Z-Pinch Experiment. The 15 magnetic field probe array lining the accelerator produces the magneto grams, Fig. \ref{fig:det_mag} and \ref{fig:def_mag}. The end wall was removed for the purposes of data collection to allow exhaust plasma from the accelerator to freely flow into the exhaust chamber (not shown).}
        \label{fig:zaphd}
    \end{figure*}

    The ZaP-HD experiment, Fig. \ref{fig:zaphd}, is well suited for this study with its 27 kJ capacitor bank that can be variably charged up to 9 kV and discharged in 100 $\mu$s. This high energy and rapid discharge creates currents in excess of 100 kA, lying well inside the region of validity for the Maecker equation. It is also unique in its gas injection scheme. Instead of a more typical axial injection at the start of the gun, there are eight azimuthally spaced Parker high-vacuum gas puff valves that are radially injected at the start of the gun. Additionally, there is another gas puff valve that diffuses its gas through a manifold halfway down the annulus. This can create varying neutral gas loads that are not uniformly decreasing down the length.
    \par While ZaP-HD is often used to study flow Z-pinch compression, acceleration studies can be performed by removing the end wall to provide outflow for the exhaust plasma and disabling the compression bank. It is worth noting that the presence of a conducting wall in close proximity to the exhaust plasma may alter the resulting plasma jet formation, but should not change the behavior of the accelerator itself. 
    \par
    The acceleration region is equipped with 15 magnetic field probes that are spaced every 5 cm from the exit to 75 cm into the accelerator. They are actively integrated and digitized at 10 MHz. This provides robust measurements of the magnetic flux as it travels down the accelerator. The voltage being applied to the electrodes is measured via a circuit of high voltage resistors and Pearson probes while the current is directly measured via a Rogowski coil positioned around the cathode. 
    \newpage
    \subsection{Test Campaign Overview}
    The goal of this test campaign was to give a coarse sampling of the operating points of ZaP-HD's accelerator. The outer and inner valves can be timed and pressurized independently of each other. The gas valves are nominally triggered before the capacitor bank is discharged and through initial testing it was found that any timing later than -0.5 ms caused unsafe voltage reflections which resulted in voltage spikes. The valve timings were then selected to provide a wide range of gas loading variations through timings of -0.5 ms to -1.7 ms in time steps of 0.3 ms. The earliest timing was chosen based on the limit of a prefill condition. The thermal speed of room temperature hydrogen is approximately 1.7 km/s. In the 1.7 ms, the hydrogen gas would have sufficient time to completely fill the 1 m accelerator. Both the outer and inner valves were scanned through these timings, creating 25 initial conditions. Each group of gas timings was tested at an applied voltage of 5, 7, and 9 kV. The plenum pressure of the gas valves was also scanned through three set points. The first two were of equal inner and outer settings of 4500 torr and 5000 torr. Lastly, a split pressure of 2000 torr on the inner valve and 5600 torr on the outer valve aimed to provide a concentrated gas load at the breech.
    
\section{Deflagration vs Detonation Determination}
The determination of wave mode was done using the characteristic flux front captured on a magnetogram.~These heatmaps show the spatio-temporal evolution of the magnetic field. As discussed in section II, detonations will create a non-linear position-time curve whereas deflagrations will produce a linear flux trend. Additionally, the sharper magnetic field rise caused by a detonation wave can also be a defining characteristic and tracked. This occurs as the detonation wave ionizes more neutrals and begins to compress the plasma axially. This will result in a nonlinear increase in a given axial position's magnetic field when the plasma arrives. 
\par This phenomenon was used to aid in the detection of detonation versus deflagration. Each axial position was analyzed to see if the second derivative of the magnetic field near flux start was nonzero. If multiple sequential probes showed this trait, the flux front was marked as detonation and fitted with either a parabolic or exponential trajectory. The decision between the fits was chosen based on Bayesian information criterion. Both the linear deflagrations and nonlinear detonations were then compared to the real data with an RMSE. If the RMSE was less than five centimeters, the fit was accepted as it now predicted the magnetic flux front to higher accuracy than the 5 cm spaced probes. 
    \begin{figure}
        \centering
        \includegraphics[width=\linewidth]{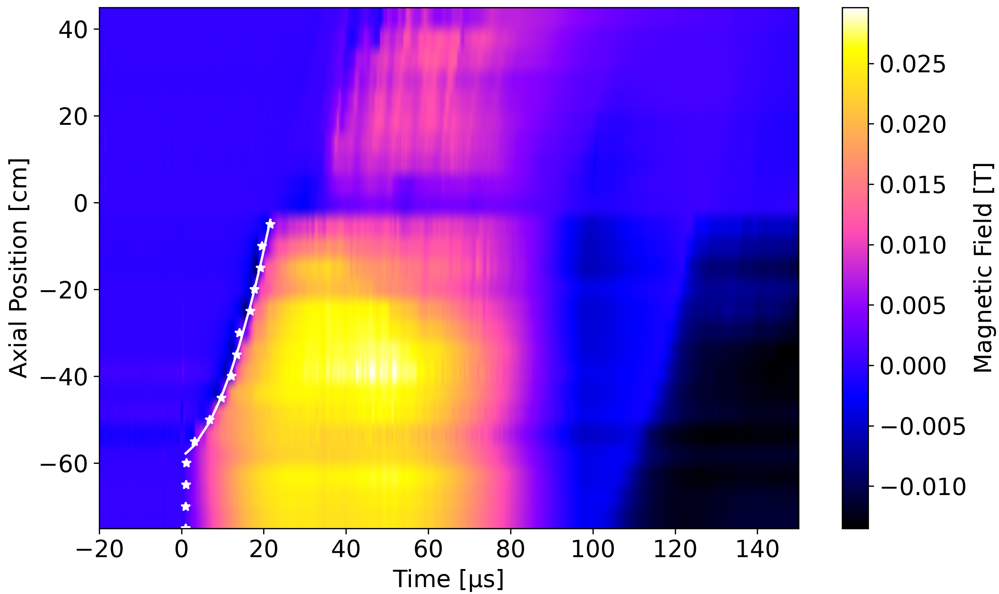}
        \caption{Characteristic magnetogram that corresponds to a detonation event demonstrating a curved flux trend from pulse 260624063. Each white point indicates the 5\% start of the flux at each axial position. The parabolic trend was chosen based on BIC and fits with an RMSE of 1.46 cm with a front speed of 4.35 cm/$\mu$s.}
        \label{fig:det_mag}
    \end{figure}
     The position axis on the magnetograms references relative positioning to the end of the acceleration region. Positive values correspond to the region downstream of the nosecone while negative values lie within the accelerator itself. 
    \begin{figure}
        \centering
        \includegraphics[width=\linewidth]{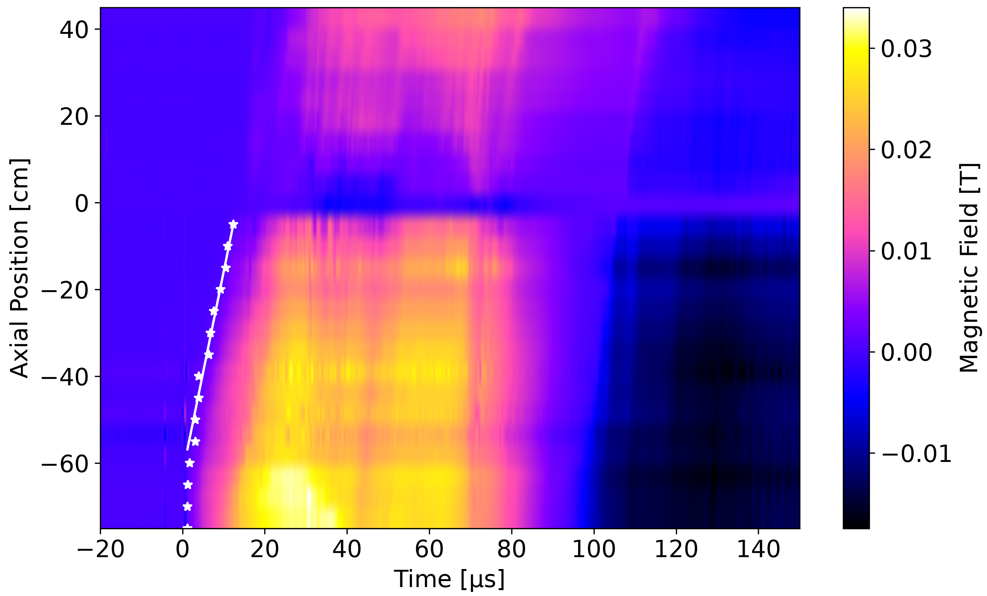}
        \caption{Characteristic magnetogram that corresponds to a deflagration event demonstrating a linear flux trend from pulse 260724036. Each white point indicates the 5\% start of the flux at each axial position. The linear trend fits with an RMSE of 1.86 cm with a front speed of 4.64~cm/$\mu$s.}
        \label{fig:def_mag}
    \end{figure}

\section{Analysis}
    The combination of magnetograms and electrical diagnostics enabled the calculations of how the gas timing and drive voltage affect wave front velocity, mass flow and wave mode. The speed and wave mode were determined by the initial flux front and the mass flow was calculated as an average over the pulse duration.
    \subsection{Neutral Gas Loading Effects}
\begin{figure}
        \centering
        \includegraphics[width=\linewidth]{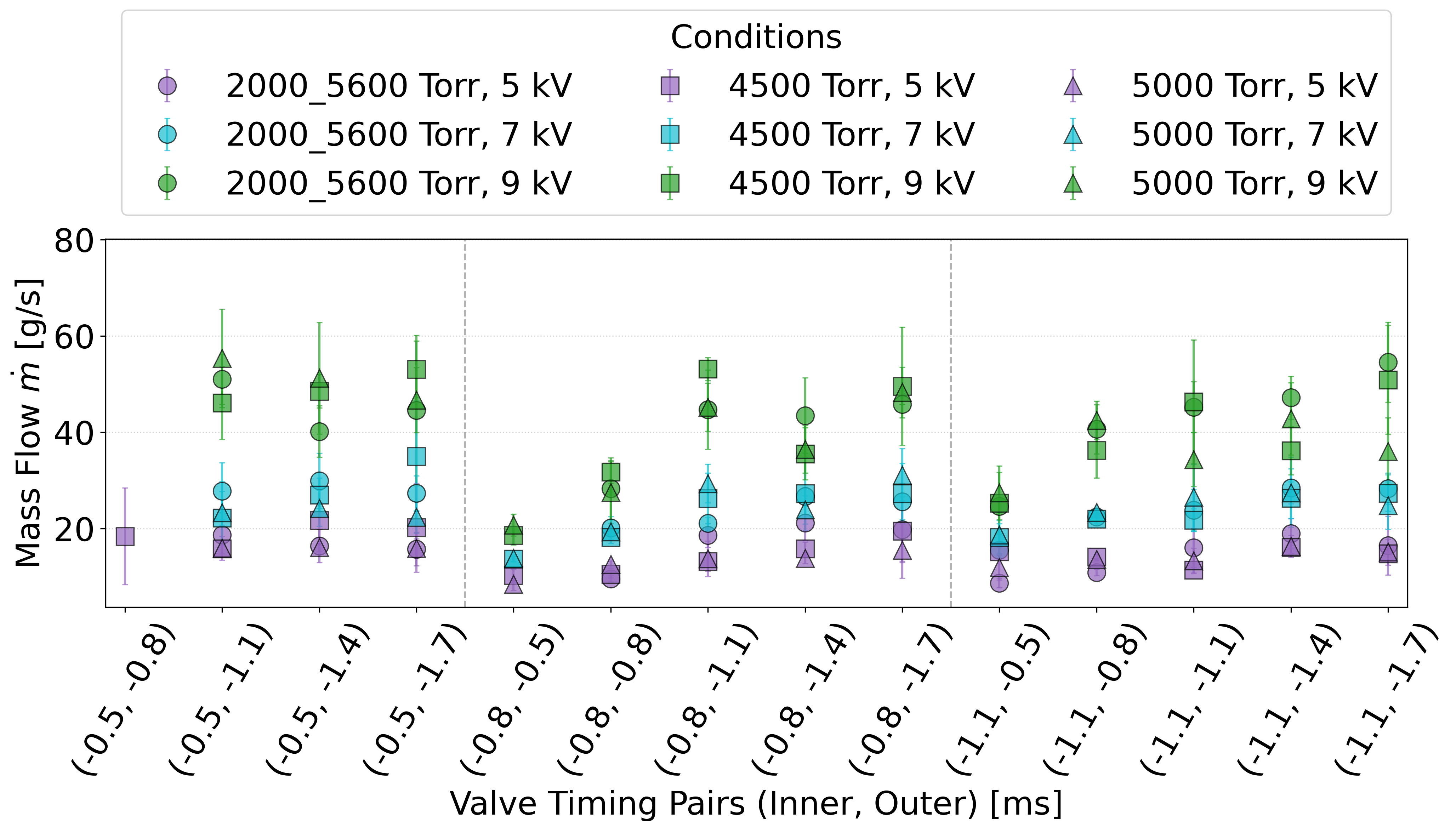}
        \caption{Mass flow increases steadily as the outer valve is pushed earlier for any inner valve settings for all voltages and plenum pressure settings. Once the outer valve reaches -1.1 ms that trend ceases and levels off for the remainder of valve timing pairs as now sufficient gas is introduced into the accelerator as to not starve it.}
        \label{fig:mdotvtime}
    \end{figure}

\begin{figure}
        \centering
        \includegraphics[width=\linewidth]{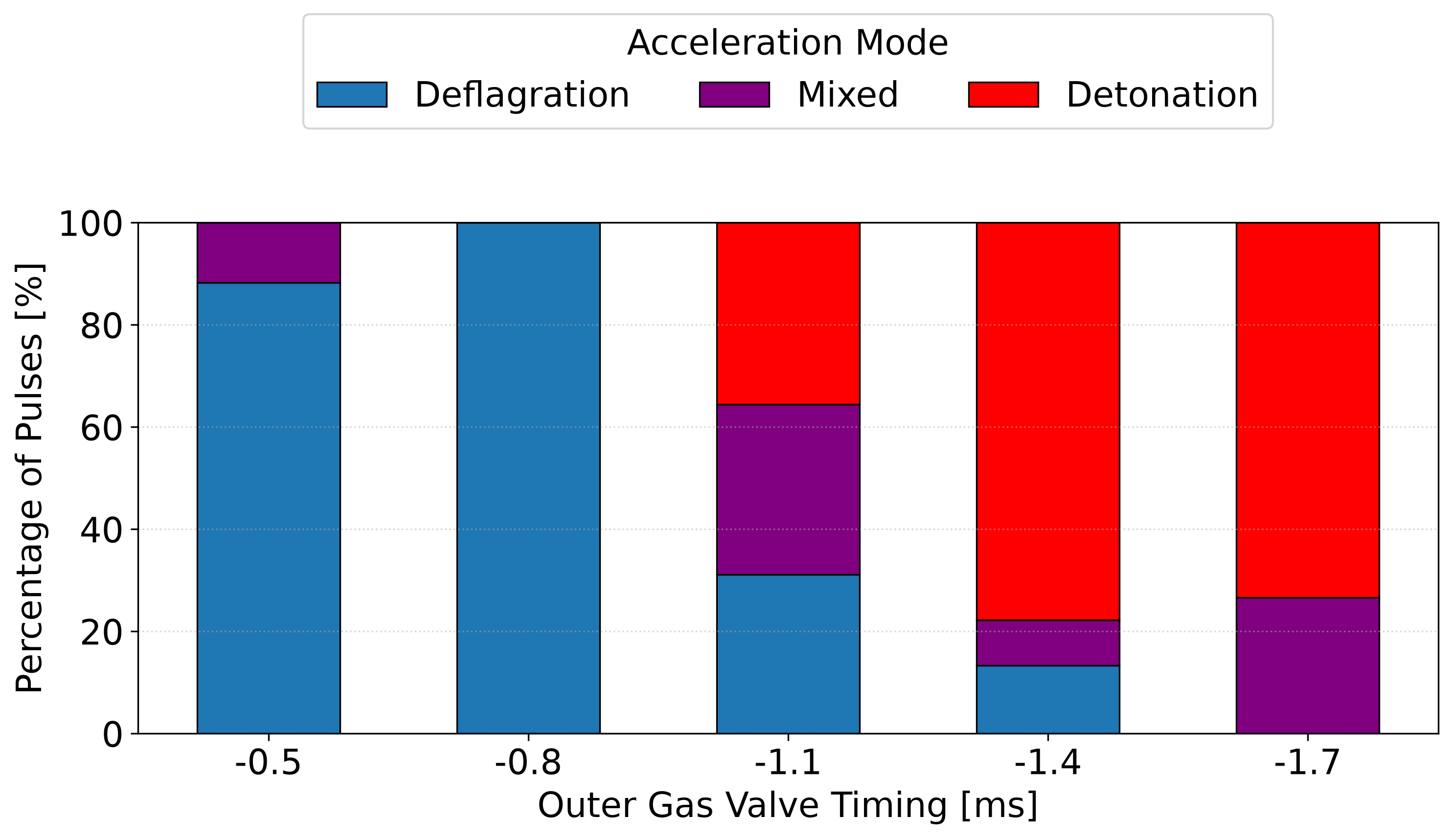}
        \caption{The acceleration wave mode was strongly controlled via the outer gas valve time setting. As the timing moved from near Paschen law standoff conditions at -0.5 ms to near prefill conditions at -1.7, the dominant wave present shifted from deflagration to detonation. This happened independent of voltage or plenum pressure suggesting a reliance on gas distribution rather than specific pressure-density relations.}
        \label{fig:modevtiming}
    \end{figure}

    The timing of the gas valves changed the distribution of the gas within the accelerator annulus before voltage was applied. The gas valves take 3 ms to completely empty their plenum, with the peak mass flow occurring from 0.5 to 2 ms into the discharge. These values were determined experimentally through measuring the vacuum pressure increase near the gas valve. The substantially longer valve operation compared to the pulse length of 100 $\mu$s has benefits and drawbacks. Because the valves take on the order of milliseconds to discharge, there is always gas being injected during the pulse. This prevents any late time voltage standoff or arcing from a lack of operating gas. The downside to this timescale mismatch is that for very late timings that are tied to deflagration modes, only a small fraction of the total gas is injected during the plasma pulse. This results in increased EMI seen in Fig. \ref{fig:def_mag} in comparison to Fig. \ref{fig:det_mag}. This trend is apparent on the left side of Fig. \ref{fig:mdotvtime}.
    Each subsection of Fig. \ref{fig:mdotvtime}, separated with vertical dashed lines, holds the inner valve constant while varying the outer timing. Any trends seen within these dashed lines reflect outer valve controlled variables, whereas trends seen across the entire chart are controlled by the inner valve timing. The continued increase in mass flow rate within each section of Fig. \ref{fig:mdotvtime} reflects the availability of more neutral gas to the accelerator before the voltage is applied. This is not an effect of changing wave mode as Fig. \ref{fig:massflowvvelocity} shows no delineation between deflagration or detonation producing more mass flow.  
    Once the outer valve is timed at least 1.1 ms before voltage, the trend of the outer valve controlling the mass flow rate ceases. This also coincides with the region in Fig. \ref{fig:modevtiming}, where one wave mode no longer dominates. As the outer valve is pushed earlier, the wave mode transitions primarily to detonation waves.   
    The wave mode in Fig. \ref{fig:modevtiming} was determined by averaging over five pulses from the same machine setting. If 80\% of the pulses agreed on the wave mode, it was considered to likely repeat that wave mode. If instead, less than 80\% of the pulses agreed on the wave mode, it was considered mixed as either a detonation or deflagration could happen depending on variance to initial conditions. The gas valves have a mechanical jitter of approximately 100 $\mu$s. If the operating regime is near a point that is sensitive to initial conditions, then this jitter would affect what kind of initial gas distribution is formed and subsequently what wave is present in the accelerator.
    \par While gas valve timing strongly affects the wave mode, neither the applied voltage nor the gas valve pressure produced a clear trend. Beyond 1.1 ms of outer valve timing, the valves also do not have a significant effect on mass flow or speed. Both of these output parameters were driven by the applied voltage and were also independent of the plenum pressure. The distribution of neutral gas is then the driver behind which wave dominates within the accelerator. 
    \par Recalling the gas dynamics and T-tube analogy\cite{Cheng} can help shed light on the reasoning behind this finding. In a closed T-tube, the mixture will detonate as it starts inside of the gas mixture. When the end of the T-tube is opened and gas is flowed in, the wave will deflagrate as it begins at the boundary between high pressure-density gas and low pressure-density background. Knowing what the initial gas loading distribution is and where breakdown occurs can give insight into why certain gas distributions favor a given wave type.
    \par
\begin{figure}
        \centering
        \includegraphics[width=\linewidth]{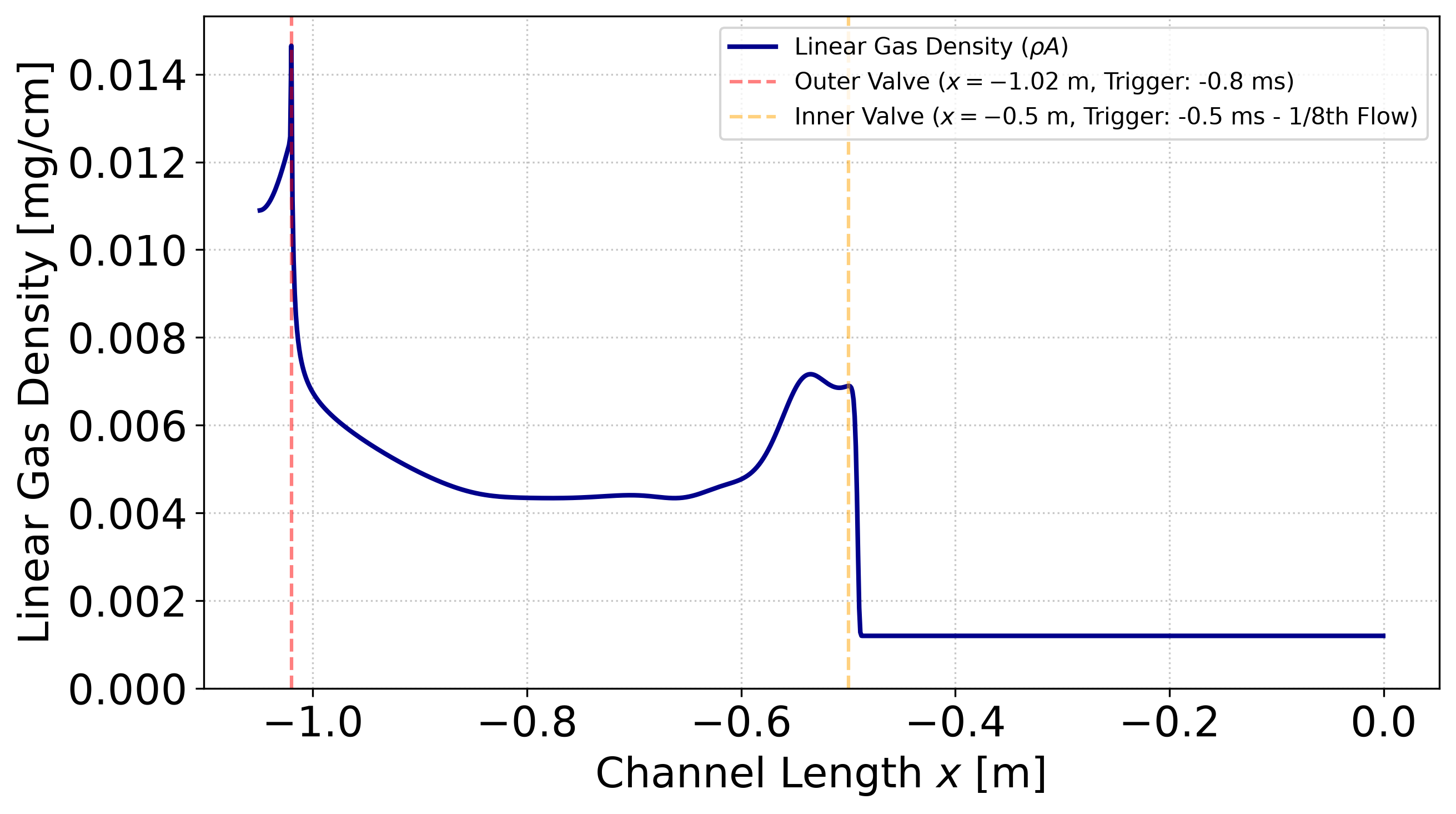}
        \caption{1D linear neutral gas density simulation using a forward Euler method to estimate gas loading before electric discharge consistent with deflagration behavior. This gas loading is created from a late timing of the outer valve. The expansion front of the neutral gas into vacuum allows for deflagration to start as it can expand the plasma into vacuum. The vacuum is represented by the numerical floor below 0.002 mg/cm.}
        \label{fig:deflagration gas loading}
    \end{figure}

\begin{figure}
        \centering
        \includegraphics[width=\linewidth]{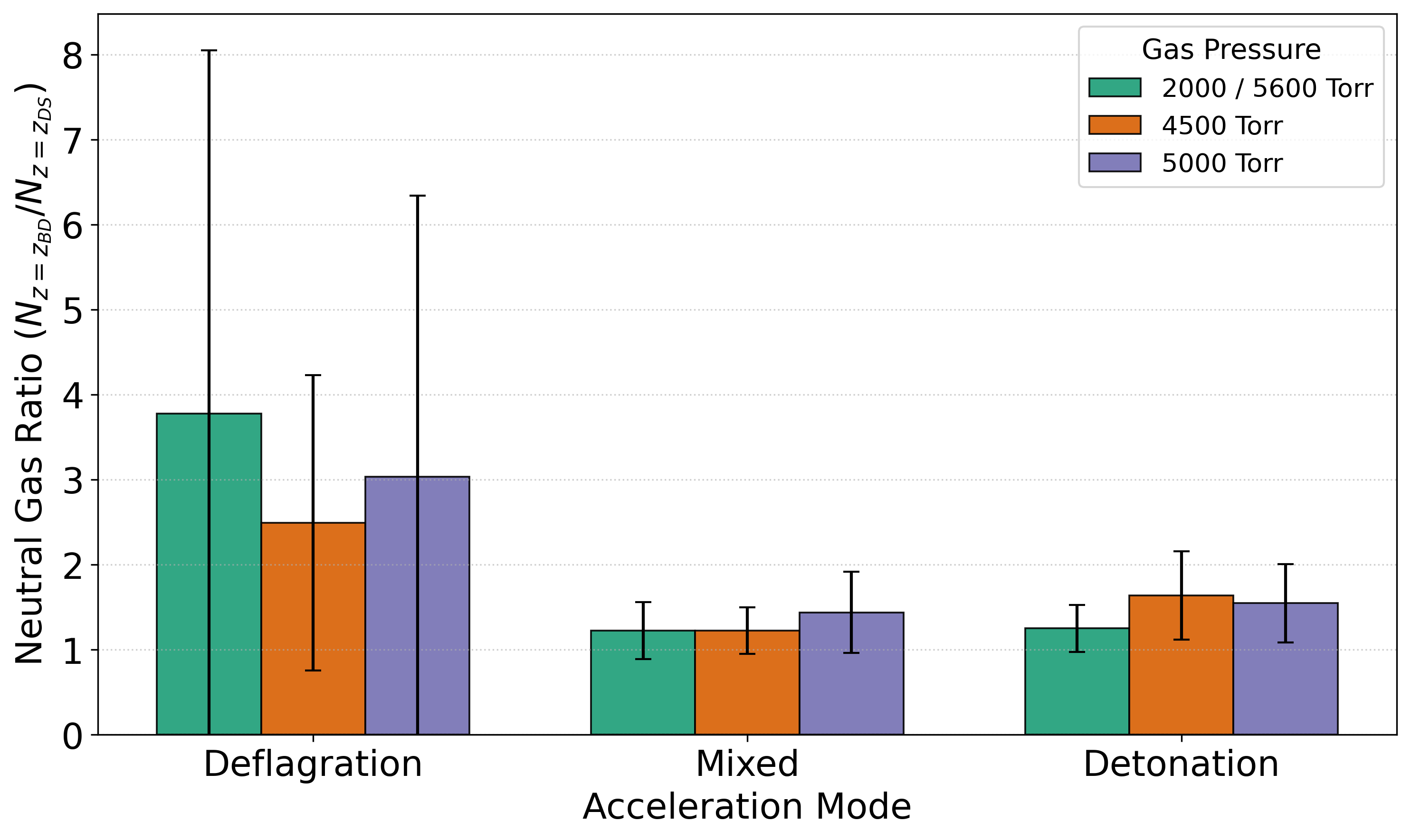}
        \caption{Neutral gas ratio between the linear density at the breakdown location compared to the linear density in the rundown region ahead of the breakdown point. For deflagration to occur, a greater than 2 ratio is needed compared to the approximate ratio of unity for a detonation. The large error bars for deflagration stem from larger variances in gas preload and the limitation of only having breakdown detection back to -75~cm. For some late outer valve timings, the breakdown location may truly be upstream -75~cm.}
        \label{fig:gas ratio}
    \end{figure}

 Solving the 1D mass, momentum and energy conservation equations for an ideal gas utilizing a forward Euler solver provides insight into the distribution of initial gas within the accelerator. The breakdown location ($z=z_{BD}$) found by examining the magnetograms, Fig. \ref{fig:det_mag} and \ref{fig:def_mag}, can then be used to draw analogs with the T-tube experiment. The breakdown location is defined as where there is a time dependence on the rise of magnetic flux. In both magnetograms shown, the breakdown point is -60 cm. The current sheet, starting at -60 cm, creates a return current through the cathode at -60 cm, creating uniform flux rise in the breech region. Flux only appears downstream of this breakdown point once the Lorentz force takes effect to move the flux. For both neutral gas loading conditions, the breakdown location starts just behind the peak of neutral density. 
    \begin{figure}
        \centering
        \includegraphics[width=\linewidth]{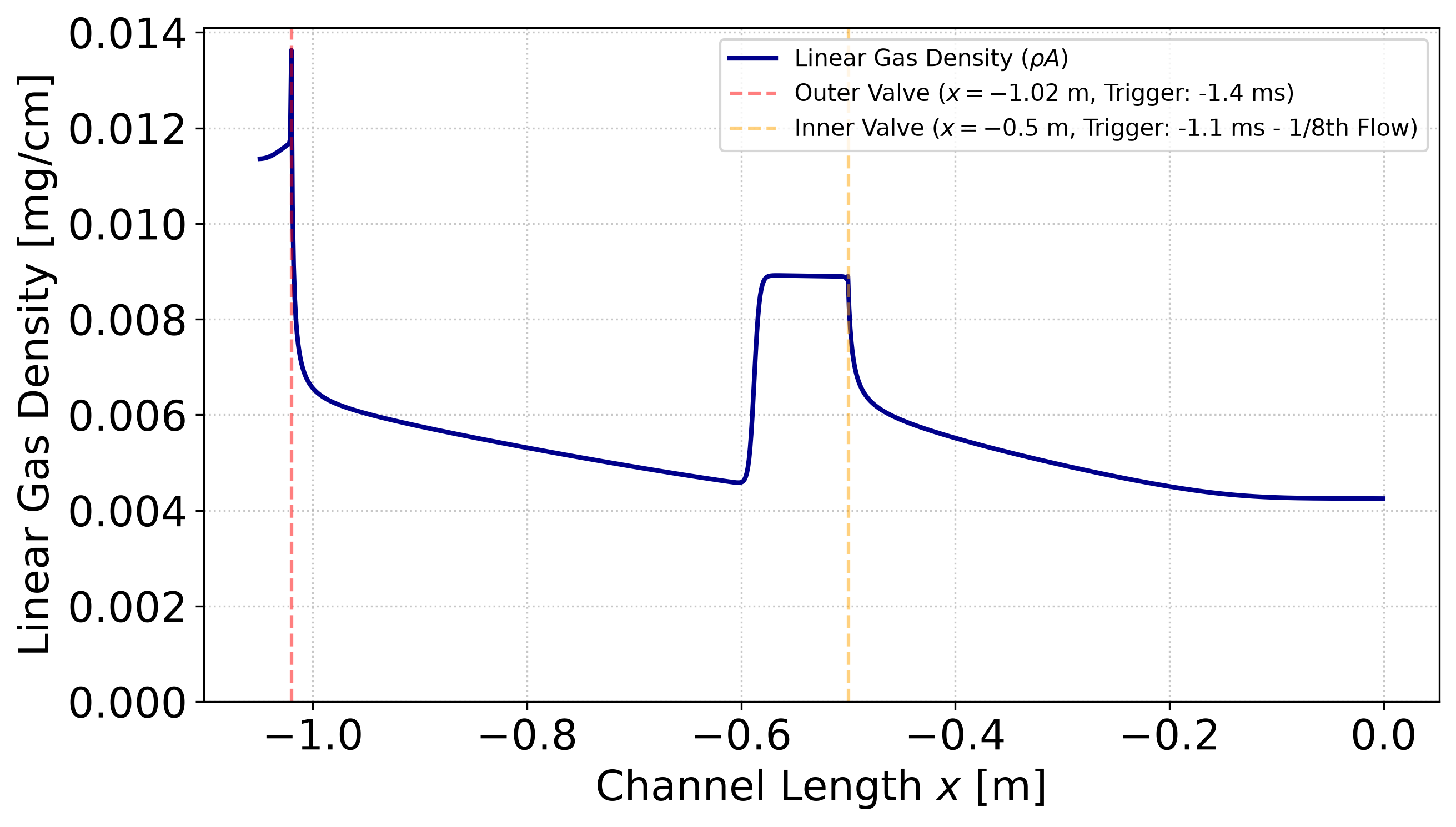}
        \caption{1D linear neutral gas density simulation using a forward Euler method to estimate gas loading before electric discharge consistent with detonation behavior. This gas loading is created from an early outer valve timing, creating a peak near the breech and flat topped density near the inner gas valve. From magnetograms, Fig. \ref{fig:det_mag}, detonation breakdown often occurs around -0.6 m which would correspond to the back side of this density flat top. This aids in the formation of a snowplow as the plasma must move through this region of high neutral density.}
        \label{fig:detonation gas loading}
    \end{figure}
    The defining differences between these density peaks is the cause of their formation and distribution toward the channel exit. In the case of Fig. \ref{fig:detonation gas loading}, the flat top density is created from the interaction between the expansion fronts of the inner and outer valves. Because the outer valve is timed sufficiently early, its gas front is able to expand to the exit of the gun, creating a near prefill condition. In contrast, Fig. \ref{fig:deflagration gas loading} has an outer time early enough where the expansion front of the outer gas valve has not made it to the end of the accelerator.  
    When breakdown occurs for the detonation case in Fig. \ref{fig:detonation gas loading}, the peak of neutrals is ionized and must push into a comparable level of neutrals ahead in the channel. This forces additional ionization and collisions, compressing the plasma and driving up pressure. This sets up the conditions for a shock front to form and a detonation wave to dominate. In contrast, when the expansion front in Fig. \ref{fig:deflagration gas loading} is ionized, it does not have to compete with other neutrals. It is free to expand into the low density background, favoring the formation of a deflagration wave as specific volume is increased. This behavior is consistent with Fig. \ref{fig:gas ratio} where the ratio of linear gas density at the breakdown location ($N_{z=z_{BD}}$) is compared to the linear density ahead of breakdown($N_{z=z_{DS}}$) defined at the point -20 cm. For deflagrations to occur frequently, the linear gas density at the breakdown location needs to be at least double that immediately downstream. For the wave to ionize more neutrals, it must rely on the neutrals being fed from the breech rather than utilizing neutrals downstream. That is in contrast to the nearly uniform ratio for mixed and detonation events where the wave moves into the neutrals downstream to continue ionization. The significant error bars in the deflagration operating mode stem from the larger variance in gas loading and the limitation of not having magnetic field probes past -75 cm. For late gas timings, the neutral expansion front seen in Fig.~\ref{fig:deflagration gas loading} can be between -90~cm to -80~cm. The farthest back breakdown point that can be detected is -75 cm. If the neutral expansion front hasn't reached this location, the numerical background of the simulation is compared to itself, creating the lower error bars. When the gas timing is such that the expansion front coincides with the breakdown point, this creates the higher end of the error as the ratio is taken across the jump condition. 
    \subsection{Applied Voltage Effects and Wave Theory Comparison}
\begin{figure}
        \centering
        \includegraphics[width=\linewidth]{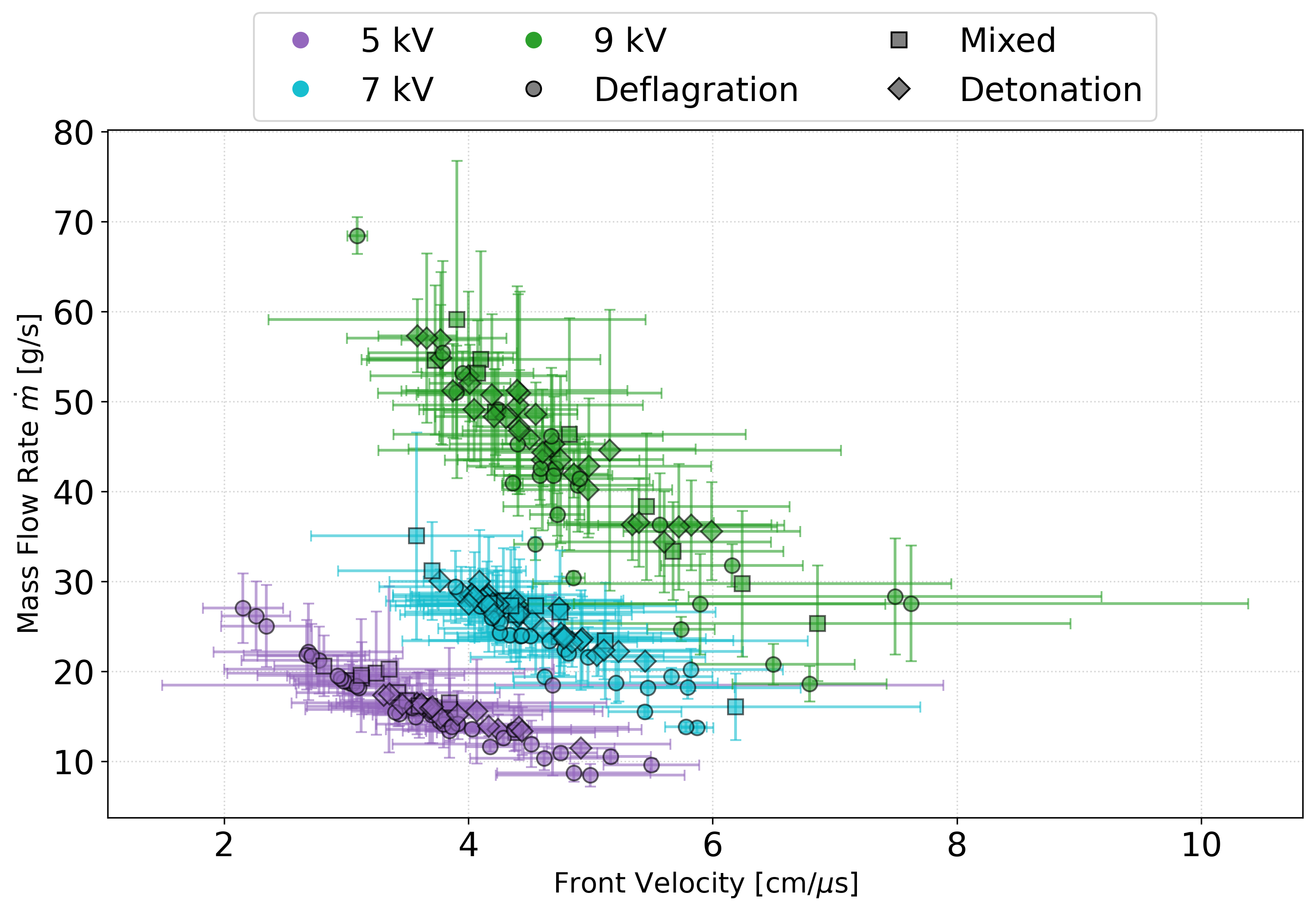}
        \caption{Mass flow rate vs front velocity for all test points of varying wave modes and applied voltages. Increasing the voltage from 5 kV to 7 kV appreciably changed both the velocity and mass flow. This trend with velocity does not continue with the increase to 9 kV whereas the mass flow rate does.}
        \label{fig:massflowvvelocity}
    \end{figure}

    While increasing the applied voltage to the accelerator continued to increase the resulting mass flow, the same is not true for front velocity, which may be different than the plasma velocity. Fig.~\ref{fig:massflowvvelocity} illustrates the trends between front velocity and mass flow for all applied voltages and wave modes. Each voltage is neatly grouped together with an increase in both velocity and mass flow between 5 kV and 7 kV. Once the voltage is increased to 9 kV however, the velocity does not continue to increase while the mass flow does. This points to a possible limit in the front velocity\cite{vlimit} that is not seen in the mass flow trend. If the assumption is taken that the CIV of hydrogen, including the energy for dissociation, is limiting the speed, then the quantity of measured front speeds can be compared to that 5.5 cm/$\mu$s limit. Taking into account deviations in the collected data, this would put 96\% of the velocities under this limit implying that the front velocity in the accelerator is limited by the CIV. The measured speeds above the CIV were found to be cases where the front was starved of neutrals and was likely reaching full ionization and therefore uncoupled from the CIV limit. These pulses resulted from gas loading consistent with deflagration and at the upper extrema of the whiskers in Fig.~\ref{fig:gas ratio}. The largest ratios are created from the latest gas timings of -0.5 ms where less than 10\% of the available gas in the plenum had been injected. It is also interesting to note that there was no clear delineation between detonation or deflagrations creating a higher mass flow or velocity compared to one another. 
    \subsection{Deflagration Theory Comparison}
    \par The combination of the calculated mass flow and velocities from Fig. \ref{fig:massflowvvelocity} are then used to compute the thrust parameter for comparison to wave theory for deflagration events. For the known upstream magnetic field in the deflagration wave, the various operating points were compared with Eq. \ref{eq:thrust_gamma}. The field value taken was the max during a pulse when the deflagration wave could be considered quasi-steady state. However, no solution to Eq. \ref{eq:thrust_gamma} could be found using the thrust parameter and magnetic field measured. This was likely due to the limitations of the 1D model and the Maecker equation. The solutions are quadratic in nature and only depend on the device geometry. Solutions to the 1D equations are therefore independent of electrical characteristics or gas loading.
    \par It was found through analysis of the magnetograms, that the deflagration wave was not stationary. This implies insufficient mass flow to maintain steady-state.
    
    \subsection{Detonation Theory Comparison}
\begin{figure}
        \centering
        \includegraphics[width=\linewidth]{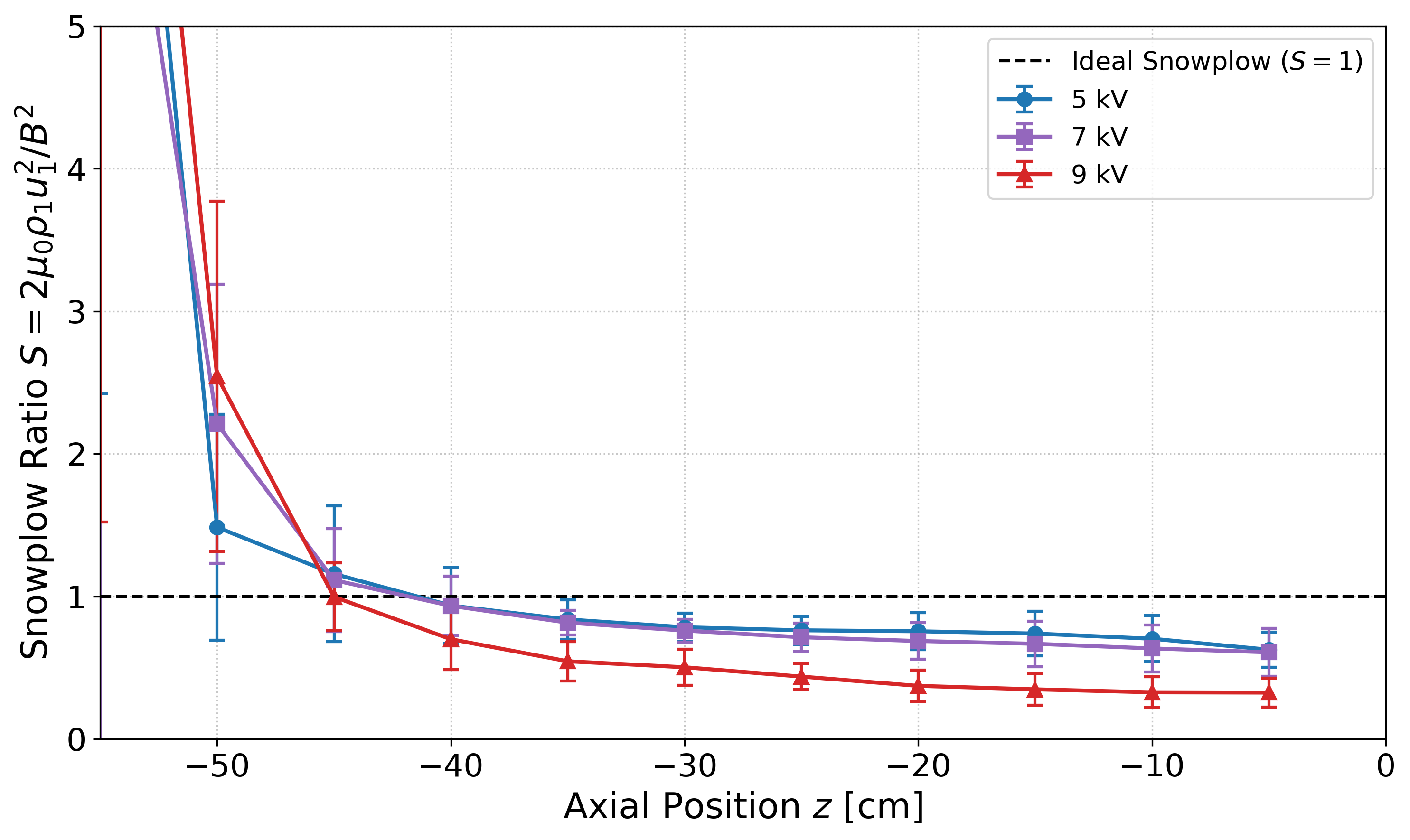}
        \caption{Experimentally measured snowplow ratio as the wave front progresses down the accelerator. Near the breakdown point, the neutral ram pressure far exceeds the driving magnetic pressure as current ramps up. This ratio drops below one quickly as the wave makes it through the highest neutral density shown in Fig. \ref{fig:detonation gas loading} before leveling off below S=1.}
        \label{fig:snow plow ratio}
    \end{figure}

    A consistent trend was observed in the behavior of the value $S$ for all detonation conditions. When breakdown first occurred, generally around -55 to -60 cm, the ram pressure of the neutral gas far exceeded the magnetic pressure as current was still ramping up. As magnetic pressure built, the front made its way through the initial large neutral density between -60 and -50 cm, Fig. \ref{fig:detonation gas loading}. This caused the ratio to quickly drop to near unity, which is consistent with a piston-driven snowplow. As the front continued further down the annulus, the snowplow ratio asymptoted to a value below unity and exhibited a dependence on the drive voltage, Fig. \ref{fig:snow plow ratio}. For both 5~kV and 7 kV operation, the asymptotes are near $S=3/4$. Once the drive voltage was increased to 9 kV, there was a discernible drop in the ratio to $S<0.5$. This data is consistent with the assumption that ZaP-HD produces strongly overdriven snowplows. Furthermore, the unique behavior of the 9 kV case between Fig.~\ref{fig:massflowvvelocity} and Fig.~\ref{fig:snow plow ratio} can be linked to shed light on how the CIV can affect the thermodynamics of the front and where Chapman-Jouguet may be relevant for plasmas. With the CIV setting the upper speed limit at 7 kV operation, the additional energy input into the system with 9 kV cannot go into wave speed. Rather, it goes into additional magnetic energy which may be utilized for increased ionization, leading to higher mass flow. Chapman-Jouguet can be used to describe a plasma detonation if precursor ionization is absent \cite{liberman}. For $S\leq1$ detonations, the Chapman-Jouguet hypothesis fails and shocks are governed by MHD. The extra magnetic energy in 9 kV discharges may increase the precursor ionization in the neutrals immediately downstream of the wave through Faraday's law \cite{Courant_Friedrichs}. 
\section{Discussion}
The key findings of this paper are consistent with Alfv\'{e}n's critical ionization velocity limiting the front's speed for non-neutral-starved cases for both deflagrations and detonations. The proposed mechanism behind this limit is voltage clamping due to the plasma load. The drift velocity can be equated to current sheet parameters through
\begin{equation}
    \frac{E}{B}=\frac{V_{sheet}}{L'I},
    \label{eq:volt clamp}
\end{equation}
where $V_{sheet}$ is the voltage across the current sheet, $L'$ is the time rate of change of inductance and $I$ is the current through the sheet. $L'$ is a constant that only depends on accelerator anode and cathode radius
\begin{equation}
    L'=\frac{\mu_0}{2\pi}\text{ln}\left(\frac{r_a}{r_c}\right).
    \label{eq:L'}
\end{equation}
Unfortunately, the direct test of this hypothesis, given measured parameters, was inconclusive. For cases where the front was starved of neutrals due to late gas timings, speeds in excess of the CIV were seen, further supporting previous studies \cite{choureiri_CIV}. \par This data also supports the literature on these plasma fronts often being a composite rather than pure detonation or deflagration \cite{Cheng}. Fig.~\ref{fig:det_mag} shows evidence of a slow backward traveling deflagration wave following the exit of the detonation from the accelerator. Additionally, Fig.~\ref{fig:def_mag} shows a detonation wave with a higher increased flux input (yellow vs magenta coloring) following the initial deflagration wave. \par ZaP-HD's accelerator demonstrated piston-driven snowplows that exhibit a following deflagration event rather than pure Chapman-Jouguet sustained fronts. Additionally, the deflagration magnetograms illustrate dynamic and translating deflagration waves rather than ideal steady-state, non-mobile fronts. 
\par The novel gas loading of ZaP-HD allowed for the determination of how to control the primary mode of acceleration. Altering the neutral gas loading controls the evolution of the front from the breakdown location. If the neutral density ratio from breakdown location to rundown location is not sufficiently high, then the front will preferentially detonate. With a ratio greater than two, the front has the ability to expand the plasma into relatively low neutral density and form a deflagration. More detailed 3D gas loading simulations would be required to refine the bounds of this ratio.  
\par In addition to the limits of 1D gas loading, the limits of the 1D treatment for deflagrations were also apparent. The resulting steady state solution for 1D ideal MHD deflagrations coupled with thrust from the Maecker equation only depended on the geometry of the device and not driven current or gas loading. This led to no solutions for the magnetic ratio given real experimentally measured front speeds and inferred mass flows. For the detonation case, $S$ values near unity for the 5 and 7~kV cases were measured, demonstrating consistency with piston-driven snowplow behavior. In the 9~kV case, the value of $S$ fell well below unity. This is consistent with the CIV velocity limit forcing extra energy into the magnetic piston. 
\par When designing an accelerator for SFS Z-pinch fueling, great care is needed in how the neutral gas is loaded and maintained. If speeds greater than the CIV are needed, a neutral starved front or 100\% ionization is required. In the case of deflagration, significant continued neutral mass input is necessary to prevent wave transit within the annulus. Since steady 1D treatments for detonation propagation are insufficient, additional studies into how the radial and axial gas distribution affects the parameter $S$ are needed.

\section{Conclusions}
The University of Washington's ZaP-HD experiment was utilized to study the effects of initial gas loading and applied voltage on accelerated plasma in a coaxial accelerator for SFS Z-pinch fueling. The front speed, mass flow rate and primary acceleration wave were identified for each operating point as the gas timings, pressures and voltages were varied. These parameters were measured via an array of magnetic field probes and current measurements. The Maecker formula was used to estimate the thrust parameter and was compared with ideal MHD for a deflagration wave. The limitations of the 1D treatment yielded no solution and the magnetograms show evidence of unsteady/transient deflagration waves. A snowplow ratio of a detonation was examined and found to rapidly decrease from $\gg1$ to near unity for 5 and 7~kV operation and fell well below unity for 9~kV operation. This drop to near unity is consistent with strongly overdriven snowplow behavior. The additional energy from 9~kV operations entered the magnetic piston rather than the wave speed, which further lowered $S$. This finding is consistent with the CIV limit. The mass flow rate scaled with applied voltage continuously while scaling for front velocity stopped after 7 kV as it was limited by the critical ionization velocity. This limit could be overcome by operating in a neutral-starved front mode. In the detonation regime, ZaP-HD consistently produced overdriven snowplows that trailed a composite deflagration. Interestingly, the front speed and mass flow were invariant to whether they were driven by a detonation or deflagration. The main driver behind the wave mode responsible for acceleration was the initial distribution of gas present where breakdown occurred. This distribution was primarily driven by the outer gas valve timing, with longer diffusion times creating detonation as the breakdown point occurred within the neutral gas distribution rather than at the gas-vacuum boundary. The initial gas distribution must be carefully tuned and coupled with the expected drive voltage and wave mode for ideal SFS Z-pinch fueling. Large mass flows are needed to sustain steady state deflagrations and continued high neutral density preloading is needed to keep detonations near snowplow drive ($S\approx1$).

\section{Acknowledgments}
This material is based in part on research sponsored by the Air Force Office of Scientific Research under agreement number FA9550-26-1-B161. The U.S. Government is authorized to reproduce and distribute reprints for Governmental purposes notwithstanding any copyright notation thereon.

\nocite{*}
\bibliography{citations}

@PREAMBLE{
 "\providecommand{\noopsort}[1]{}" 
 # "\providecommand{\singleletter}[1]{#1}%" 
}

@article{Choueiri,
author = {Choueiri, Edgar Y.},
year = {1998},
month = {09},
pages = {744-753},
title = {Scaling of Thrust in Self-Field Magnetoplasmadynamic Thrusters},
volume = {14},
number = {5},
journal = {Journal of Propulsion and Power},
doi = {10.2514/2.5337}
}

@article{Underwood,
author = {Underwood, Thomas C. and Loebner, Keith T. K. and Miller, Victor A. and Cappelli, Mark A.},
year = {2019},
month = {02},
pages = {2588},
title = {Dynamic formation of stable current-driven plasma jets},
volume = {9},
journal = {Scientific Reports},
number = {9},
doi = {10.1038/s41598-019-39827-6}
}

@article{Computation_investigation,
author = {Subramaniam, Vivek and Underwood, Thomas and Raja, Laxminarayan and Cappelli, Mark},
year = {2018},
month = {02},
pages = {},
title = {Computational and experimental investigation of plasma deflagration jets and detonation shocks in coaxial plasma accelerators},
volume = {27},
journal = {Plasma Sources Science and Technology},
doi = {10.1088/1361-6595/aaabec}
}

@techreport{exp_and_theo_of_coaxail,
  author = {Michels, Charles J. and Johansen, Albert E.},
  title = {Experimental and Theoretical Performance of Coaxial Plasma Guns},
  institution = {National Aeronautics and Space Administration, Lewis Research Center},
  year = {1966},
  month = {July},
  number = {NASA TN D-3469},
  address = {Washington, D.C.}
}

@inproceedings{Scale_effects,
author = {Andrenucci, Mariano and Paganucci, F. and Frazzetta, Marta and LaMotta, G. and Schianchi, G.},
title     = {Scale Effects on the Performance of {MPD} Thrusters},
booktitle = {Proceedings of the 22nd International Electric Propulsion Conference},
series    = {IEPC},
number    = {IEPC-91-123},
address   = {Viareggio, Italy},
month     = {oct},
year      = {1991},
}

@inbook{thruster_scaling,
author = {A. J. Kelly and R. G. Jahn},
title = {{MPD} thruster scaling},
booktitle = {19th  International Electric Propulsion Conference},
publisher = {IEPC},
year = {1987},
doi = {10.2514/6.1987-997},
}

@article{Cheng,
author = {Cheng, Dah},
year = {1970},
month = {09},
pages = {305},
title = {Plasma deflagration and the properties of a coaxial plasma deflagration gun},
volume = {10},
journal = {Nuclear Fusion},
doi = {10.1088/0029-5515/10/3/011}
}

@inproceedings{stanford_plume_character,
title     = {Plume Characterization of Gas-Fed Pulsed Plasma Deflagration Thrusters},
author    = {Loebner, Keith T. K. and Underwood, Thomas C. and Fabris, Andrea Lucca and Cappelli, Mark A. and Szabo, James J.},
booktitle = {Proceedings of the International Electric Propulsion Conference (IEPC) / International Symposium on Space Technology and Science (ISTS)},
year      = {2015},
month     = {jul},
note      = {Paper IEPC-2015-434p / ISTS-2015-b-434p}
}

@article{blowby,
author = {Cassibry, Jason and Thio, Yong Chia and Wu, S.},
year = {2006},
month = {05},
pages = {053101},
title = {Two-dimensional axisymmetric magnetohydrodynamic analysis of blow-by in a coaxial plasma accelerator},
volume = {13},
journal = {Physics of Plasmas},
doi = {10.1063/1.2196245}
}

@article{Shumlak,
author = {Shumlak, U.},
title = {Z-pinch fusion},
journal = {Journal of Applied Physics},
volume = {127},
number = {20},
pages = {200901},
year = {2020},
month = {05},
issn = {0021-8979},
doi = {10.1063/5.0004228}
}

@article{Marshall,
author = {Marshall, John},
title = {Performance of a Hydromagnetic Plasma Gun},
journal = {The Physics of Fluids},
volume = {3},
number = {1},
pages = {134-135},
year = {1960},
month = {01},
issn = {0031-9171},
doi = {10.1063/1.1705989}
}

@article{applied_field,
title = {Performance and discharge characteristics of Applied–Field {MPD} thruster in accordance with ring magnet position},
journal = {Vacuum},
volume = {230},
pages = {113674},
year = {2024},
issn = {0042-207X},
doi = {https://doi.org/10.1016/j.vacuum.2024.113674},
url = {https://www.sciencedirect.com/science/article/pii/S0042207X24007206},
author = {Haewon Shin and Kil-Byoung Chai and Holak Kim},
}

@article{vlimit,
author = {Thom, K. and Norwood, J. and Jalufka, N.},
year = {1964},
month = {11},
pages = {S67-S70},
title = {Velocity Limitation of a Coaxial Plasma Gun},
volume = {7},
journal = {The Physics of Fluids},
doi = {10.1063/1.1711094}
}

@book{Courant_Friedrichs,
    author = {Courant, R. and Friedrichs, K. O.},
    title = {Supersonic flow and shock waves},
    publisher = {Interscience Publishers},
    year = {1948}
}

@article{doi:10.2514/6.1965-123,
author = {R. A. Gross},
title = {Strong ionizing shock waves},
journal = {Review of Modern Physics},
year = {1965},
volume = {37},
pages={724}
}

@article{liberman,
    author = {M. A. Liberman and A.L. Velikovich},
    title = {The theory of ionizing shock waves in a magnetic field. Part 2. Transverse, normal and switch-off shock waves and the piston problem},
    journal = {Journal of Plasma Physics},
    year = {1981},
    volume = {26},
    pages = {55-81}
}

@article{og_zaphd,
    author = {Shumlak, U. and Nelson, B. A. and Claveau, E. L. and Forbes, E. G. and Golingo, R. P. and Hughes, M. C. and Oberto, R. J. and Ross, M. P. and Weber, T. R.},
    title = {Increasing plasma parameters using sheared flow stabilization of a Z-pinch},
    journal = {Physics of Plasmas},
    volume = {24},
    number = {5},
    pages = {055702},
    year = {2017},
    month = {02},
    issn = {1070-664X},
    doi = {10.1063/1.4977468},
    url = {https://doi.org/10.1063/1.4977468}
}

@article{zap_accel,
    author = {Hughes, M. C. and Shumlak, U. and Golingo, R. P. and Nelson, B. A. and Ross, M. P.},
    title = {Quasi-steady accelerator operation on the {ZaP} Flow {Z}-Pinch},
    journal = {AIP Conference Proceedings},
    volume = {1639},
    number = {1},
    pages = {88-91},
    year = {2014},
    month = {12},
    issn = {0094-243X},
    doi = {10.1063/1.4904784},
    url = {https://doi.org/10.1063/1.4904784}
}

@conference{choureiri_CIV,
    author = {E. Y. Choueiri and A. J. Kelly and R. G. Jahn},
    booktitle = {AIAA 85-2037},
    title = {The manifestation of {Alfven's} hypothesis of critical ionization velocity in the performance of {MPD} thrusters},
    year = {1985}
}

@article{aflven,
    author  = {Alfv{\'e}n, H.},
    title   = {Collision between a Nonionized Gas and a Magnetized Plasma},
    journal = {Reviews of Modern Physics},
    year    = {1960},
    volume  = {32},
    pages   = {710--713},
    doi     = {10.1103/revmodphys.32.710}
    
}

@phdthesis{RH_diagram,
author = {Driscoll, Robert},
year = {2016},
month = {02},
school = {University of Cincinnati},
title = {Investigation of Sustained Detonation Devices: the Pulse Detonation Engine-Crossover System and the Rotating Detonation Engine System}
}

\end{document}